\documentclass[twocolumn, trackchanges]{aastex701} 
\definecolor{trackchange}{cmyk}{0,1.0,0.6,0.2}

\usepackage{multirow}

\usepackage{graphics,epsf}
\usepackage[utf8]{inputenc}
\usepackage{amsmath}                
\usepackage{amsfonts}               
\usepackage{amssymb}                
\usepackage{epsfig}                 
\usepackage{graphicx}               
\usepackage{float}
\usepackage{color}
\usepackage{multirow}               
\usepackage{tabularx}
\usepackage{array}

\hypersetup{
    colorlinks=true,
    linkcolor=red,   
    urlcolor=cyan}

\usepackage[colorinlistoftodos]{todonotes}

\newcommand{\s}{{~\rm s}}

\newcommand{\g}{{~\rm g}}
\newcommand{\G}{{~\rm G}}
\newcommand{\K}{{~\rm K}}
\newcommand{\erg}{{~\rm erg}}

\begin{document}

\title{Jet-shaped point-symmetric core-collapse supernovae might be common in the Galactic plane}

\author{Ealeal Bear}
\affiliation{Department of Physics, Technion - Israel Institute of Technology, Haifa, 3200003, Israel; 
ealeal44@technion.ac.il, soker@technion.ac.il}
\email{soker@technion.ac.il}

\author[0000-0003-0375-8987]{Noam Soker}
\affiliation{Department of Physics, Technion - Israel Institute of Technology, Haifa, 3200003, Israel; 
ealeal44@technion.ac.il, soker@technion.ac.il}
\email{soker@technion.ac.il}

\begin{abstract}
We examine 44 radio images of known and probable supernova remnants (SNRs) published in a recent catalog and conclude that most have or had point-symmetric ejecta morphologies consistent with shaping by two or more pairs of jets, as described by the jittering-jet explosion mechanism (JJEM). The morphologies of 26 SNRs are too messy (e.g., no clear boundaries with the interstellar medium (ISM) or severely distorted morphologies suggesting interaction with the ISM).  In three SNRs, we identify a robust point-symmetric morphology, defined by two or more pairs of opposite structural features (relative to the center); two of these are new point-symmetric identifications. In eight SNRs, we find possible point-symmetric morphologies. In seven SNRs, we identify an elongated morphology, mainly characterized by two arcs, which we attribute to the projection of barrel-shaped ejecta on the plane of the sky. We assume that these SNRs that are near the Galactic plane are core-collapse supernova (CCSN) remnants. Based on previously identified point-symmetric CCSN remnants and JJEM simulations, we attributed these morphologies mainly to jet-driven shaping and estimate that most of the 18 classified SNRs had an originally jet-shaped, point-symmetric morphology. Our results further support the claim that the JJEM is the primary explosion mechanism of CCSNe. 
\end{abstract}

\keywords{\uat{Supernovae}{1668} --- \uat{Core-collapse supernovae}{304} --- \uat{Jets}{870} --- \uat{Stellar jets}{1607} --- \uat{Supernova remnants}{1667}}

\section{Introduction} 
\label{sec:intro}

The release of gravitational energy from the collapsing stellar core drives the explosion of massive stars as core-collapse supernovae (CCSNe) and lasts for several seconds at the core center, where a new neutron star (NS), and sometimes a black hole, is born. Only at much later times, tens of seconds to hours, does the shock break out from the star. There is no way for observations to directly infer the explosion process and its properties. The photospheric phase of a supernova can teach us a lot about the explosion, such as its energy and radioactive material, but not its internal morphology. Only CCSN remnants (CCSNRs) teach us about the explosion geometry, and hence about the explosion mechanism. Particularly, CCSNR morphologies are the only existing observable property that can robustly decide between the two competing CCSN explosion mechanisms that are intensively studied in recent years and aim at explaining most, or even all, CCSNe: (e.g., \citealt{Soker2024UnivReview, Soker2025Learning}): the jittering-jets explosion mechanism (JJEM) and the neutrino-driven (neutrino-heating) explosion mechanism.      
 
In the JJEM (\citealt{Soker2010, PapishSoker2011}; new paper from 2026:  \citealt{KlimovSoker2026, ShishkinSoker2026SNR0540, AkashiSoker2026BG11, BraudoSoker2026Pipe, ShishkinAkashiSoker2026, Soker2026DustJets, Soker2026Failed, WangShishkinSoker2026, WangShishkinSoker2026BHmass}), $\simeq 3-20$ pairs of jets with varying axes explode the star. The pairs can vary in power and jet opening angles, and the two jets in a pair may also differ in their properties.   
In the delayed neutrino-driven explosion mechanism (\citealt{BetheWilson1985_OGdelayedneutrino};
new papers from 2026: \citealt{Akaho2026, Andresenetal2026, Burrowsetal2026, Calvertetal2026, ChenCHetal2026, EggenbergerAndersenetal2026,  LuoZhaKajino2026, Mezzacappa2026, Neopaneetal2026, Maltsev2027}), neutrinos emitted by the cooling proto-NS heat the material behind the stalled shock, revive the stalled shock, and explode the star. 
In the magnetorotational mechanism, the newly born NS launches one pair of jets with a fixed axis because of the large angular momentum of the core. However, this mechanism is very rare because it requires a rapidly rotating pre-collapse core and aims at explaining only a minority of CCSNe (e.g., some recent papers, \citealt{Shibataetal2025, Mannoetal2026, PanLi2026, Griffithsetal2026, Kondratyevetal2027}). When the NS collapses to a black hole that launches one pair of fixed-axis jets, the event is termed a collapsar (e.g., \citealt{BoppGottlieb2025, Gottliebetal2025}). \cite{Kangasetal2026}, as one recent example, attributed CCSNe with explosion energies of $>2 \times 10^{51} \erg$ that the neutrino-driven explosion mechanism cannot explain to rare cases of a pair of energetic jets; but these are very rare cases that do not testify to the majority of CCSNe.
(See \citealt{Soker2025G11} for the large differences between the magnetorotational mechanism and the JJEM, and for the relation of the neutrino-driven explosion and the JJEM to other energy sources, such as magnetars.)  

The JJEM predicts that the pairs of jets that explode CCSNe leave imprints of point-symmetric morphologies in a large fraction of CCSNe. In most cases, instabilities during the explosion process, the natal kick of the NS, and interaction with the circumstellar matter (CSM) and interstellar medium (ISM) distort the CCSNRs (e.g., \citealt{SokerShishkin2025Vela}) such that the point-symmetric morphology is never pure and, in many cases, hard to recognize. In many other cases, particularly old CCSNRs in the Galactic plane where there is a dense ISM, these processes smear out the point-symmetric morphologies to the degree that they cannot be recognized.   
Recent three-dimensional hydrodynamical simulations of the JJEM (e.g., \citealt{Braudoetal2025, Braudoetal2026, AkashiSoker2026a, AkashiSoker2026BG11, BraudoSoker2026Pipe, BraudoSoker2026Precess, ShishkinAkashiSoker2026}) systematically produce point-symmetric CCSNe as well as other jet-shaped structures that resemble observed point-symmetric CCSNRs.  
In contrast, the neutrino-driven explosion mechanism and the magnetorotational mechanism do not explain point-symmetric CCSNRs; at best, they can explain stochastic non-spherical geometries, a dipole morphology, and even axial symmetry (e.g., \citealt{Wessonetal2026, Giudicietal2026}), but they fall short of accounting for point-symmetric morphologies.

For the unique role of CCSNR morphologies in deciding between the two CCSN explosion mechanisms, the identification of point-symmetric CCSNRs is of utmost significance. 
In the last five years, studies have identified more than 20 point-symmetric CCSNRs, starting with SNR 0540-69.3 (\citealt{Soker2022SNR0540, ShishkinSoker2026SNR0540}) and with the latest additions of SNR G7.7-3.7 (where \citealt{Luoetal2026G77} identified two pairs of opposite ears that \citealt{Soker2026Long} attributed to the JJEM) and HB9 \citep{Soker2027HB9}. 
The identification of point symmetrical structural features in the first twenty or so CCSNRs was relatively robust and easy because these are well studied CCSNRs, including the three iconic and most studied CCSNRs: the Crab Nebula (SN 1054; \citealt{ShishkinSoker2025Crab, Soker2026DustJets, Soker2026RNAASCrab}), Cassiopeia A (\citealt{BearSoker2025, ShishkinAkashiSoker2026}), and SN 1987A (\citealt{Soker2024NA1987A, Soker2024Keyhole, Soker2024PNSN, Soker2026SN1987Amulecular, Soker2026SN1987AFailed}). 

The CCSNRs that are the target of the present search for point symmetry have more distorted morphologies that require deeper study, and the identification is not as robust as in earlier identified CCSNRs. We examine 44 radio images of SNRs observed by the Australian Square Kilometre Array Pathfinder (ASKAP) near the Galactic plane \citep{Balletal2025}.  In Section \ref{sec:PointSymmetry} we present two newly identified point-symmetric CCSNRs from that sample. In Section \ref{sec:Sample} we examine the sample of robust and probable SNRs/strong candidate SNRs. Under the assumption that most of them are CCSNRs, we estimate the fraction of different morphologies. We summarize this study, which further supports the JJEM, in Section \ref{sec:Summary}. 

\section{Two new point-symmetric CCSNRs} 
\label{sec:PointSymmetry}

\subsection{The symmetry identification method} 
\label{subsec:Method}

The method we use to identify point symmetry and other jet-shaped structures follows the one that has been used very successfully and extensively to characterize morphologies of planetary nebulae. This method employs a careful visual inspection to identify symmetric morphological features, such as point-symmetry, axisymmetry, pairs of opposite arcs, precessing jets, lobes, and many more. A next step is the qualitative classification of planetary nebulae (e.g., \citealt{Balick1987, Parkeretal2006, Sahaietal2007, Kwok2024}; for a preliminary, more quantitative approach, see \citealt{ShishkinMichaelis2026}). Most relevant to us is that this qualitative method has successfully led to the identification of jet-shaped structures (e.g., \citealt{SahaiTrauger1998}). The next step has been to conduct numerical hydrodynamical simulations that reproduce the observed planetary nebula morphologies  (e.g., \citealt{GarciaSEguraetal2022, GarciaSEguraetal2025}), as well as planetary nebulae and CCSNRs that share morphological features (e.g., \citealt{Akashietal2018}). 
This visual inspection method has been used to reveal jet-shaped morphological features in other stellar systems, such as B[e] supergiants (e.g., \citealt{Kashi2023}) and luminous blue variable nebulae (e.g., \citealt{Kashi2024}).

The visual inspection method uses the remarkable ability of humans to examine symmetry and, by visual inspection alone, to critically identify departures from symmetry; this ability has a very large objective component. The reason is that facial symmetry is a key indicator of mate quality (e.g., \citealt{Rhodes2006, Pinheiroetal2023}). Recognition of symmetry is relatively automatic and consistent across cultures (e.g., \citealt{Rhodes2006}). Particularly, the ability to identify \textit{fluctuating asymmetries}, which are non-directional (random) deviations from perfect symmetry in bilaterally paired traits, is crucial, because fluctuating asymmetries tend to reflect health problems (e.g., \citealt{Rhodes2006}). 

Overall, we consider the visual inspection method reliable, and our classification to follow is robust.

\subsection{Identifying point symmetry in SNR  G308.73+1.4} 
\label{subsec:G308}

\begin{figure}
\centering
\includegraphics[trim=0.0cm 5.8cm 0.0cm 0.0cm ,clip, scale=0.51]{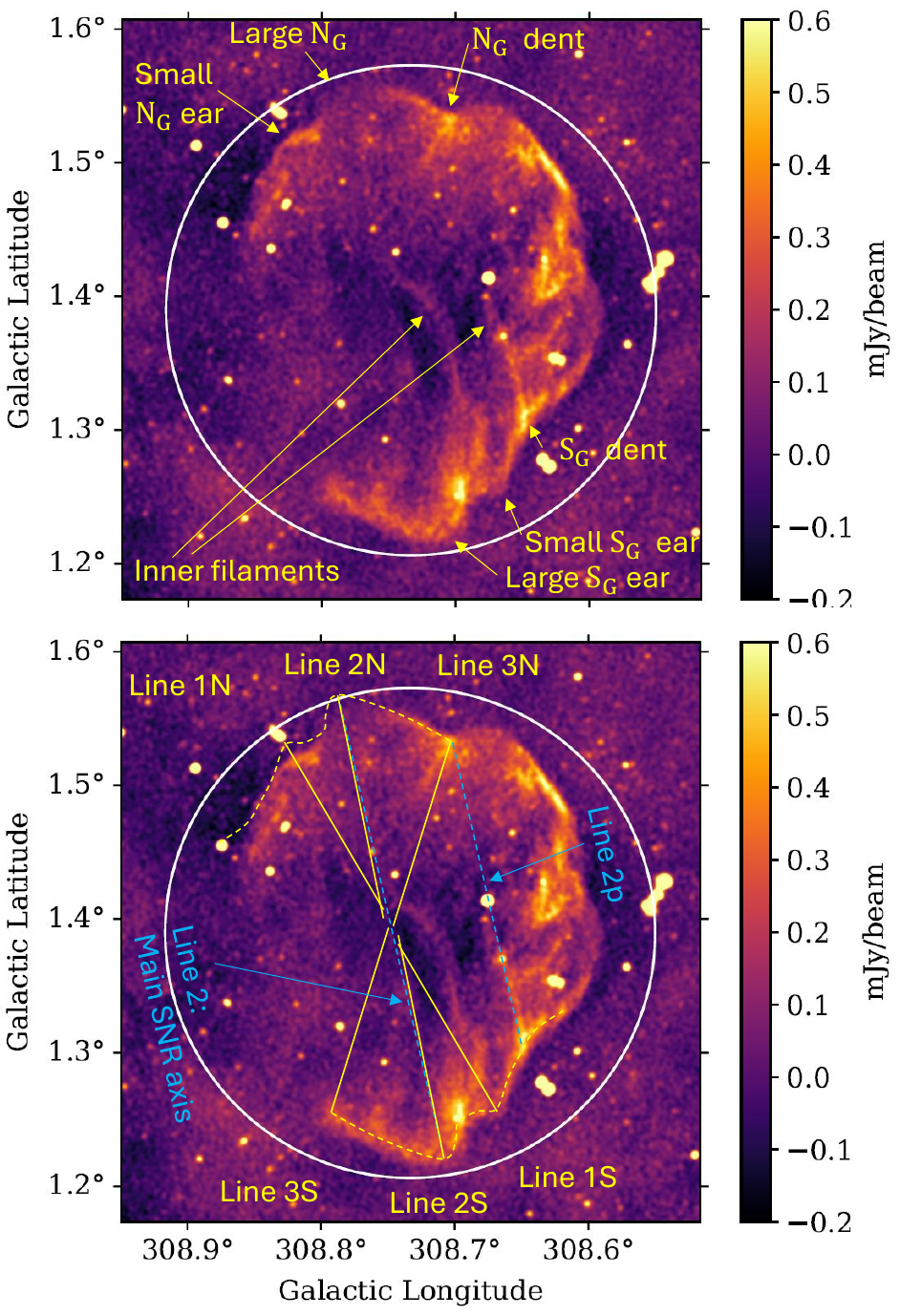} 
\caption{A radio (ASKAP 943 MHz) image of SNR G308.7+1.4, adapted from \cite{Balletal2025}, who classified it as a probable SNR/strong candidate SNR; the white circle is their mark. In the upper panel, we marked some morphological features we identified. In the lower panel, we drew the dashed yellow line at the south (in Galactic coordinates) edge of the SNR, and the three yellow lines connected to it (Lines 1S, 2S, and 3S). We rotated this structure by $180^\circ$ and placed it on the north side. The matching of the rotated lines and the northern edge of the SNR suggests a point-symmetric morphology. Line 2 (Line 2S + Line 2N) connects the Large N and Large S ears, and Line 2P is parallel to Line 2 and connects two dents.     
}
\label{fig:SNRG308714Figure}
\end{figure}

\cite{Lazarevicetal2024RNAAS} published a radio image of an SNR candidate G308.7+1.4 (G308.73+1.38), and an identification of a point source inside it which might be the NS remnant. In Figure \ref{fig:SNRG308714Figure} we present a radio image from \cite{Balletal2025}. We identify two ears and a dent in the north (in Galactic coordinates), and two ears and one dent in the south, as we mark in the upper panel of Figure \ref{fig:SNRG308714Figure}. In the lower panel, we draw a dashed yellow line at the southern bright edge (rim). We connect three solid yellow lines towards the center of the SNR: Lines 1S, 2S, and 3S, starting from the small ${\rm S_{G}}$ ear, the large ${\rm S_{G}}$ ear, and the end of the bright rim, respectively. We copy this structure of 4 lines to the north and rotate it by $180^\circ$. In the north, the three straight lines to the center are 1N, 2N, and 3N. We define Line 1 as Line 1S + Line 1N, and so for Line 2 and Line 3. We find a good match between the south and the north (in Galactic coordinates): Line 1 connects the two opposite small ears, Line 2 connects the two opposite large ears, and Line 3 connects the ${\rm S_{G}}$ dent with the end of the southern bright edge.  
We refer to Line 2 as the main SNR axis.  
%

Line 1 and Line 2 compose the robust point-symmetric morphological structure. We attribute these two pairs of ears to two pairs of jets that participated in the explosion mechanism. 
Line 3 might result from the axisymmetric structure around the main SNR axis (i.e., Line 2). We note that the line connecting the two dents, Line 2P in dashed pale blue, is parallel to Line 2. Therefore, the two dents may result from the pair of jets along Line 2. Adding to this complexity is the very pronounced asymmetry between the right and left sides: The right is very bright with a sharp edge. In contrast, the left side is open, suggesting that the ejecta on that side dispersed into the CSM or ISM. There are other point-symmetric CCSNRs that possess pronounced dipole morphology, i.e., one side is much brighter than the other. One example is Puppis A, which has a point-symmetric structure of ears, where one side is much brighter than the other \citep{Bearetal2025Puppis}. SNR G308.7+1.4 deserves deeper observations in the radio as well as in other wavebands. 
   
The dipole asymmetry might result from a dipole structure in the explosion, as in Puppis A, where, according to the JJEM, one jet in a jet pair was much more energetic than the other, due to interaction with an asymmetrical ambient medium (CSM or ISM), or both. 

The two filaments at the center of the SNR are more or less parallel to the main SNR axis and seem related to the general morphology of the structures at the SNR edge. The ISM and CSM cannot shape the inner regions much. Therefore, we attribute the shaping of the ears to two pairs of jets that exploded the CCSNR; according to the JJEM, more pairs of jets participated in the explosion, but they left no identifiable marks. 

\subsection{Identifying point symmetry in SNR G320.9-0.7} 
\label{subsec:G320}

\begin{figure}
\centering
\includegraphics[trim=0.0cm 5.8cm 0.0cm 0.0cm ,clip, scale=0.51]{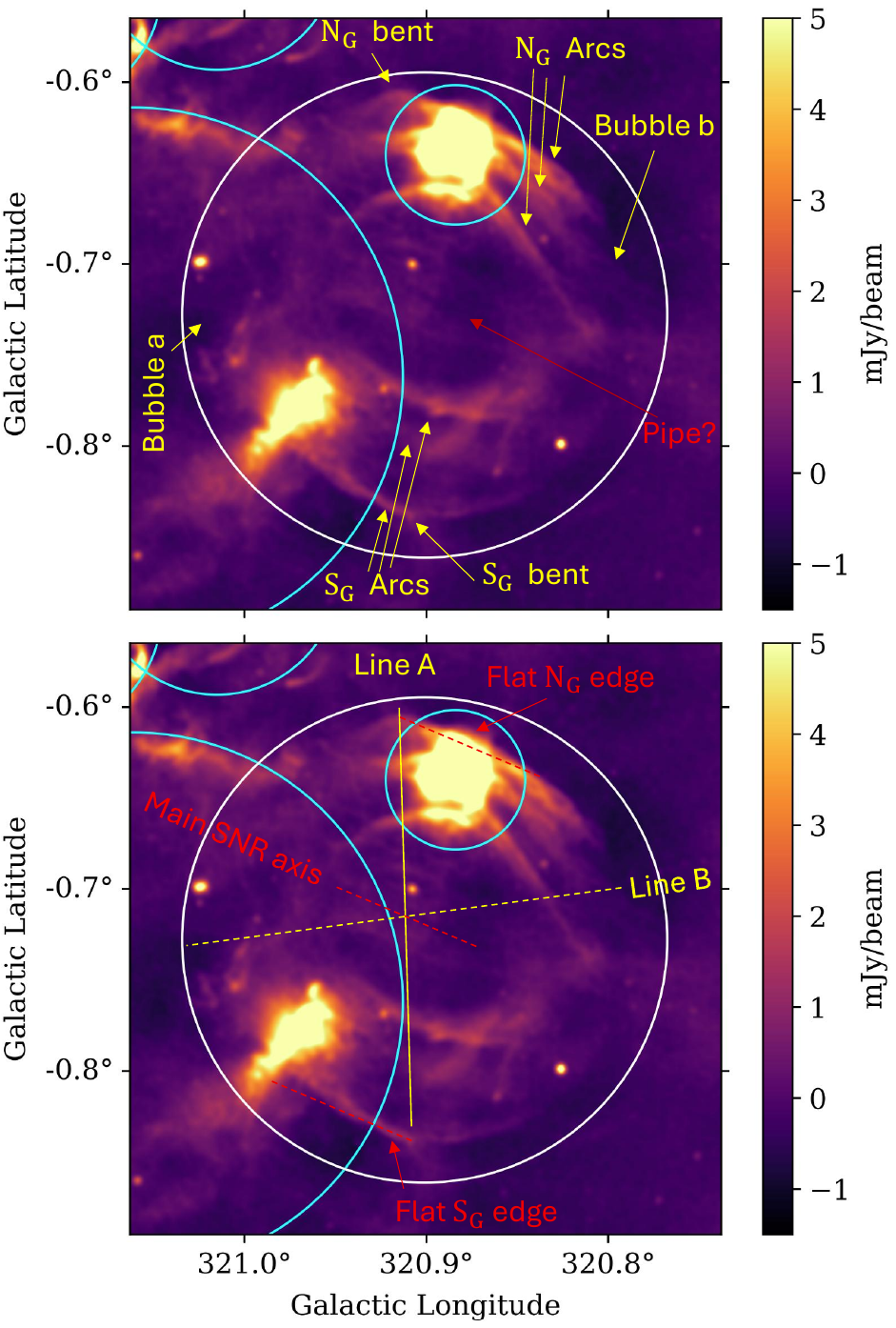} 
\caption{A radio (ASKAP 943 MHz) image of SNR G320.9-0.7 adapted from \cite{Balletal2025}, who classified it as a probable SNR/strong candidate SNR; the white and pale-blue circles are their marks, while the straight lines and all red and yellow labels are ours. In the upper panel, we marked some morphological features we identified. In the lower panel, we drew a short dashed pale-red line along the pipe, a solid yellow line (Line A) connecting the two bent points, and a dashed yellow line connecting the two bubbles (Line B). The centers of the three lines are at their crossing point. We added two pale-red dashed lines on the edges, each parallel to the central pipe line and the same length; these show the two opposite flat edges.        
}
\label{fig:SNRG320907Figure}
\end{figure}

SNR G320.9-0.7 is a new SNR candidate discovered by \cite{Balletal2025}; they classified it as a probable SNR/strong candidate SNR. The most prominent structural features are three arcs in the north (Galactic coordinates) and three in the south, as we mark on the upper panel of Figure \ref{fig:SNRG320907Figure}. We consider them to be part of three partial shells, i.e., shells with their polar caps removed (or three thin rings around the main SNR axis). We also identify a pair of opposite bent points in the north and south, and a pair of faint zones that we term bubbles a and b. We also identify a very narrow faint zone that we tentatively identify as a pipe, although it is unclear whether it is a real structure. Several other CCSNRs have pipes, e.g., \cite{BraudoSoker2026Pipe}, who attributed their existence to a pair of jets in the JJEM framework.   
%

In the lower panel of Figure \ref{fig:SNRG320907Figure}, we draw three lines with their centers at their crossing point:
Line A connects ${\rm N_G}$ bent with ${\rm S_G}$ bent; Line B connects the two bubbles, and a short dashed pale-blue line runs along the main SNR axis. The main SNR axis is along the tentative pipe, but its definition is based mainly on the three pairs of arcs, and not on the pipe. We also identify two flat edges, as marked in the lower panel; the dashed pale-red lines on the edges are the same length and parallel to the one we drew at the SNR center.   
The three lines crossing at their centers and the two opposite flat edges define the point-symmetric morphology of SNR G320.9-0.7. 

We attribute the main shaping and powering of SNR G320.9-0.7 to three pairs of energetic jets along the same axis. The point-symmetric morphologies defined by the ${\rm N_G}$ bent and ${\rm S_G}$ bent pair and by the pair of bubbles show that there were more, weaker pairs of jets. These pairs of jets exploded the progenitor of SNR G320.9-0.7 according to the JJEM.

\section{The sample}
\label{sec:Sample}

In this section, we analyze and classify all the SNR images that \cite{Balletal2025} show as known SNRs or those they classify as probable SNRs/strong candidates (we will not classify SNRs for which they provide no image). We list the three different classes where we can indicate the morphology in Table \ref{Tab:Table1}. 
\begin{table}[]
\raggedright
\begin{tabular}{|l|l|l|}
\hline
Robust point- & Possible point-  & Elongated \\
symmetric     & symmetric        & morphology \\
morphology    & morphology       &     \\     
\hline
 G308.7+1.4 & G278.9+1.3 & G286.1-1.1 \\ \hline
 G320.9-0.7 & G288.8-6.3 & G310.6+0.8 \\ \hline
 G321.3-3.9$^{\ast}$ & G299.7-0.0 & G292.3+0.6 \\ \hline
\mbox{} & G281.2-0.1 & G296.6-0.4 \\ \hline
\mbox{}  & G305.4-2.2 & G310.9-0.3 \\ \hline
\mbox{} & G317.4-1.1 & G317.6+0.9 \\ \hline
\mbox{}  & G299.3-1.5 & G321.3-0.9 \\ \hline
\mbox{}  & G310.7-5.4 &  \mbox{} \\ \hline    
\end{tabular}
\caption{The first column marks 3 SNRs that we identify as robust point-symmetric SNRs. We note that the point symmetry in SNR G321.3-3.9 is not identified in the radio image from the \cite{Balletal2025} catalog but is identified when both X-ray emission and radio emission are analyzed \citep{Soker2024CF}; hence, we mark it with an asterisk. The second column lists 8 SNRs that we identify as possibly point-symmetric, because the opposite morphological features are not sufficiently sharp and clear for robust classification as point-symmetric SNRs.  
The third column (last) contains 7 elongated SNRs, where we identify two arcs on opposite sides; for an elaborated explanation, see Sec. \ref{subsec:Elongated}.
}
\label{Tab:Table1}
\end{table}

\subsection{Messy morphology}
\label{subsec:Messy}

The structures of most SNRs (26 out of 44; G308.5-1.4, G291.0+0.1, G284.0-1.8, G284.2-0.4, G317.9-1.8, G304.1-0.2,G283.8-4.0,G304.6-3.0, G283.1-0.6, G285.0-3.2, G319.9-0.7, G320.6-0.9, G291.2-0.6, G298.0-0.2, G311.0-0.6, G311.1+1.4, G322.7-0.6, G289.6+5.8, G295.6+0.5, G300.1-1.6, G309.8-2.6, G318.9-0.5, G286.5+0.1, G289.2-0.8, G320.8-0.3 and G282.1-4.1) are too messy to allow any relevant classification. Hence, we do not include them in table \ref{Tab:Table1}. These SNRs have highly distorted morphologies and other signatures suggesting an interaction with a CSM or the ISM; this interaction erased any point-symmetric morphology that might have existed. Many of these have bright radio zones extending away from the main SNR shell, and it is unclear whether these are part of the SNR ejecta or the ambient gas. Another example is SNR G282.1-4.1. It has a clear edge in all directions, i.e., a bright enclosed rim that well defines the SNR. However, it has a distorted, messy morphology that indicates interaction with an ambient gas. Indeed, an H$\alpha$ image by \cite{Inceetal2025TJAA} shows that it interacts with gas on one side. We cannot tell whether, before this interaction, this SNR possesses any point-symmetric or jet-shaped morphology. 


\subsection{Robust point-symmetric morphology}
\label{subsec:RobustPointSymmetric}

We already identified two SNRs with a robust point-symmetric morphology in Section \ref{sec:PointSymmetry}. 

A third point-symmetric SNR demonstrates an important point. The radio image of SNR G321.3–3.9, as given by \cite{Balletal2025}, shows a prominent elongated structure. This suggests shaping by a strong pair of jets (or several pairs along the same axis), or by the ambient medium constraining expansion in two opposite directions, allowing it to expand more along the long axis. This radio image alone cannot tell us which process shaped this SNR, and we would have classified it as elongated (Section \ref{subsec:Elongated}). However, \cite{Soker2024CF} identified a point-symmetric structure in SNR G321.3–3.9 based on its eROSITA X-ray image, as presented in \cite{Mantovaninietal2024}. We expect, therefore, that a large fraction of the SNRs that we classify here as elongated SNRs will be classified as point-symmetric SNRs after deeper observations in radio and other wavebands. We expect other elongated structures, even those showing no point-symmetric morphology, to result from a very energetic pair of jets that participated in the explosion processes in the JJEM framework; only this energetic pair of jets left a morphological mark.  

The case of SNR G321.3–3.9 requires further discussion. (1) \cite{Mantovaninietal2024} classified it as a type Ia SNR based on the low abundance of Mg and Ne relative to Fe. However, this classification suffered from two uncertainties: low photon statistics and the assumption that the X-ray emission is dominated by the ejecta. But this old SNR swept up a large mass of ISM, and the ISM might dominate the emission. Therefore, their classification is not yet secure. We adopt the view of the earlier paper mentioned above that this is a CCSNR, based on its location and morphology. 
(2) Even if it turns out that SNR G321.3–3.9 is a type Ia SNR, it should not contradict our conclusion. Point-symmetric type Ia SNRs exist. The shaping of point-symmetric type Ia SNRs has been attributed to an old planetary nebula into which the ejecta expand, as in the case of the SNR G1.9+0.3 \citep{Soker2024RAAG19}.

In the sample that we study here, we robustly find three SNRs with point-symmetric morphologies. It is possible that only two of them are CCSNRs.    

An interaction with the CSM can complicate the morphology of CCSNe, particularly when the CSM and the ejecta are misaligned. A misalignment between the CSM and the prolate ejecta axes exists in SN 1987A (e.g., \citealt{Soker2026SN1987Amulecular}; the elongated prolate structure is its bipolar structure termed Keyhole). The JJEM can explain this misalignment (e.g., \citealt{Soker2026SN1987Amulecular, Soker2026Long}). \cite{WenXYangYetal2027} analyzed the ejecta-CSM misalignment of the type Ibn SN 2025kzr, as well as some other CCSNe, and suggest that such a misalignment might be common. The misaligned CSM can introduce another symmetry axis. Future 3D hydrodynamical simulations of misaligned ejecta-CSM interaction should reveal the structural features that such interactions form. We base our morphological identification on ears, arcs, a pipe, dents, and rings, all features that recent 3D hydrodynamical simulations obtained in the explosion itself, without the presence of a CSM (Section \ref{sec:intro}).

\subsection{Possible point-symmetric morphology}
\label{subsec:PossiblePointSymmetric}

This class includes SNRs that possess marginal point-symmetric structures in the radio images of \cite{Balletal2025}. Namely, they have small ears, very faint ears, or other very small and faint protrusions or dents, and their counterparts are unclear or absent. We suggest that the ejecta of these SNRs were point-symmetric, but their morphology was smeared by instabilities and interaction with the ambient gas (CSM and/or ISM).    
 
\begin{figure}
\centering
\includegraphics[trim=0.0cm 2.8cm 0.0cm 0.0cm ,clip, scale=0.70]{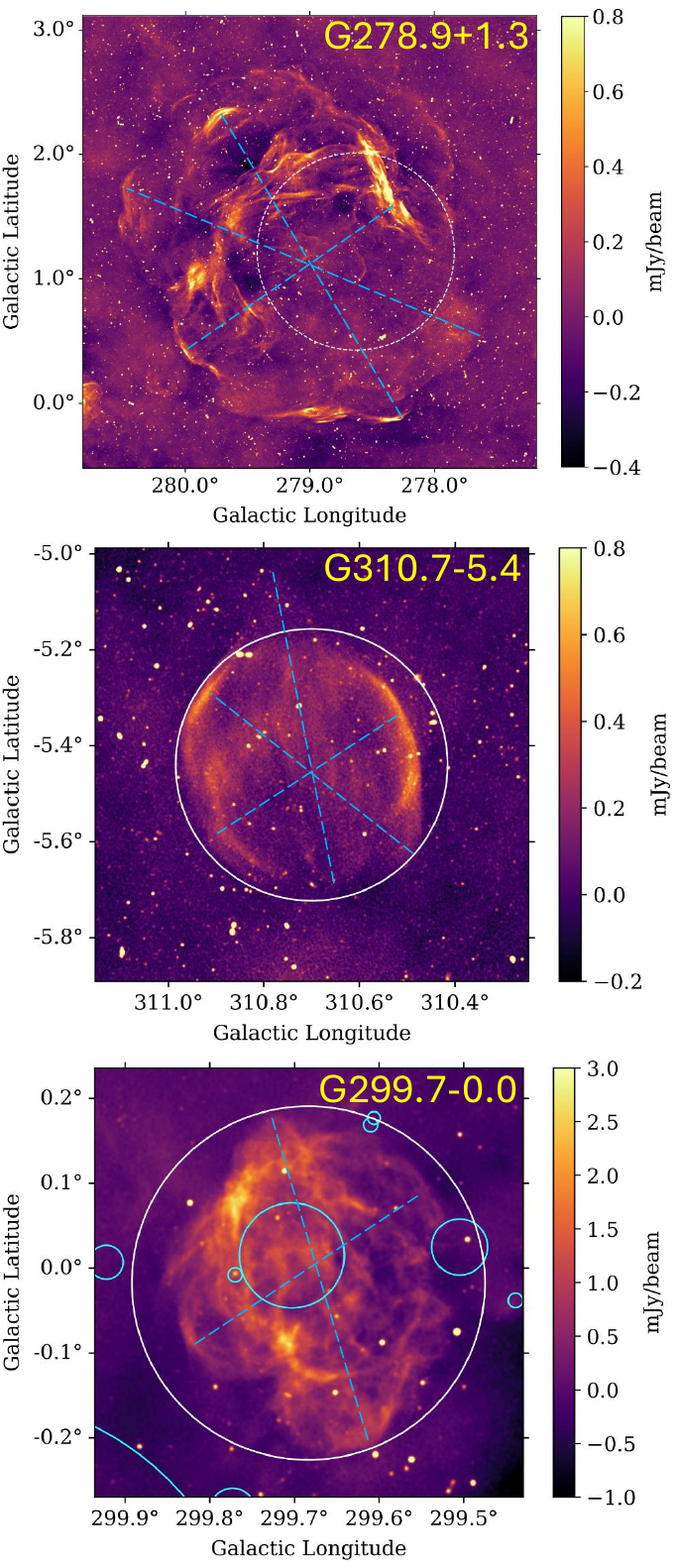} 
\caption{Three radio (ASKAP 943 MHz) images of SNRs adapted from \cite{Balletal2025}: SNR G278.9+1.3 (for a detailed study of this SNR, see \citealt{Filipovicetal2024PASA}, who termed it G278.94+1.35), SNR G310.7-5.4, and SNR G299.7-0.0. These are examples of SNRs we classify as possibly having point-symmetric morphology. The circles are from the original figures. We added labels of plausible (speculative) symmetry axes (dashed pale blue lines) that future observations and their analysis might confirm or reject. 
}
\label{fig:PossibleSNRsFigure}
\end{figure}

In Figure \ref{fig:PossibleSNRsFigure} we present three examples out of the eight SNRs in the sample. We mark tentative symmetry axes that connect opposite morphological features. We will not analyze these images further for their possible point-symmetric morphologies. We highly encourage more observations of these SNRs to reveal more morphological features. We predict that, in most of them, and possibly all, deeper observations, particularly in other wavebands, will reveal a point-symmetric morphology. 

\subsection{Elongated morphology}
\label{subsec:Elongated}

\begin{figure}
\centering
\includegraphics[trim=0.0cm 0.8cm 0.0cm 0.0cm ,clip, scale=0.65]{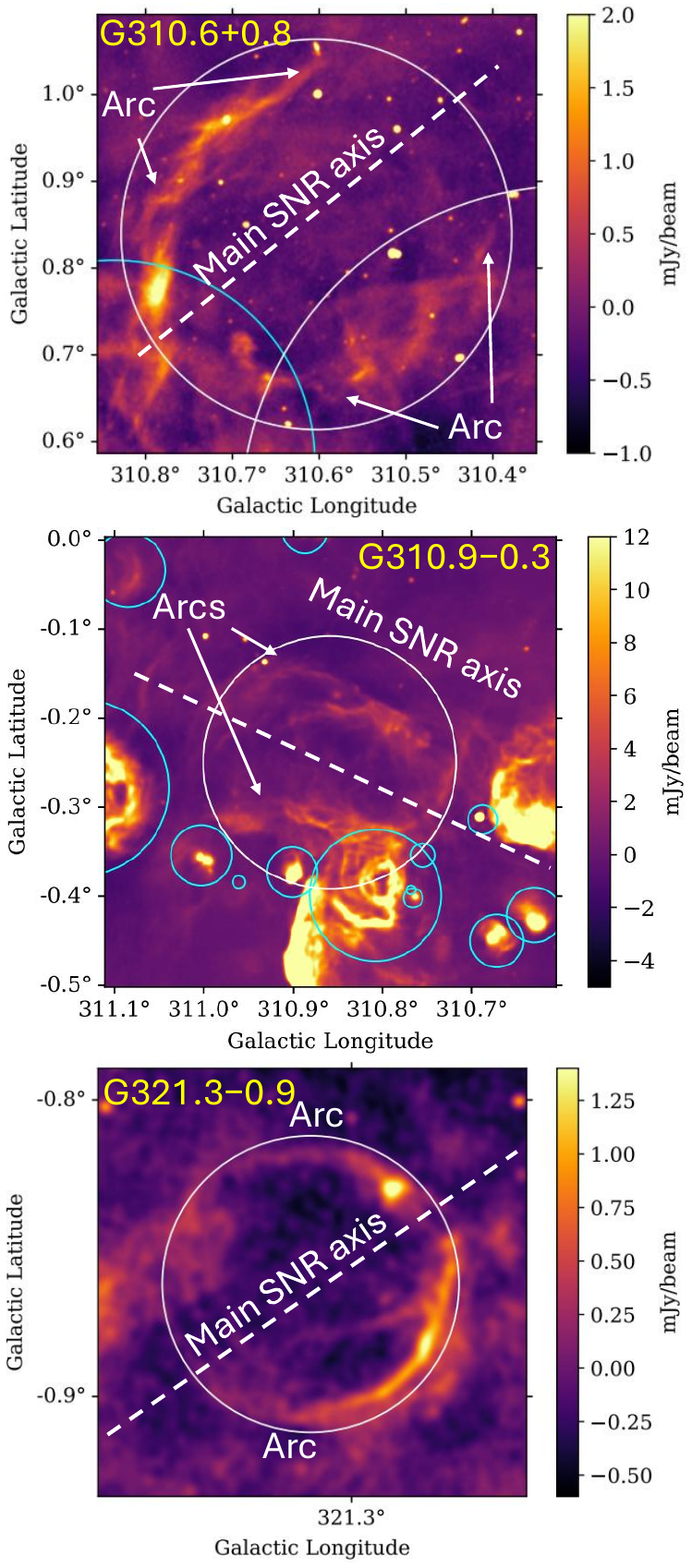} 
\caption{Three radio (ASKAP 943 MHz) images of SNRs adapted from \cite{Balletal2025}: SNR G310.6+0.8, SNR G310.9-0.3, and SNR G321.3-0.9. These are examples of SNRs we classify as having elongated morphology. The circles are from the original figures. We added labels for the SNR main axis (the white dashed line) and the arcs.  
}
\label{fig:ElongatedSNRsFigure}
\end{figure}

This morphology includes SNRs that are longer along one direction, typically with extension to both opposite sides, and/or two arcs on two opposite sides. In figure \ref{fig:ElongatedSNRsFigure}, we present three images from \cite{Balletal2025} of three SNRs we classify as having elongated morphologies, out of 7. 
SNR G321.3-0.9 (lower panel of Figure \ref{fig:ElongatedSNRsFigure}) has a large-scale circular boundary composed of two arcs. It can also be defined as having two opposite openings. We define the axis between the arcs, which goes through the two openings, as the main SNR axis. In the framework of the JJEM, an energetic pair of jets (or two or more pairs with aligned axes) shaped this structure.  
SNR G310.6+0.8 and SNR G310.9-0.3 (upper two panels) also have two arcs, but the distance between the centers of the two arcs is smaller than the long axis parallel to the arcs and between them. 

According to the JJEM, more pairs of weaker jets participated in the explosion mechanism, and the ejecta morphology at early times was most likely point-symmetric. The clumpy appearance of the three SNRs suggests that instabilities and interaction with a CSM and ISM smeared the point-symmetric morphology, leaving only the prominent axis shaped by an energetic pair of jets. 

We are also aware of the possibility that interaction with the CSM and ISM shaped this structure, including magnetic fields in the ISM (e.g., \citealt{Slaneetal2024Galax}). In general, the ISM can shape SNRs (e.g., \citealt{Liangetal2025RAA, XiaQetal2025RAA}), including ISM that was shaped by the CSM (e.g., \citealt{ShenJYetal2024}), and so is the ISM magnetic field (e.g., \citealt{Villagraetal2020, Preteetal2025}), which can shape two opposite arcs (e.g., \citealt{WuZhang2019RAA}). 
However, we attribute the elongated morphology and the pair of arcs to the explosion process because other CCSNRs, such as G321.3-3.9 that we discussed in Section \ref{subsec:RobustPointSymmetric}, have an internal structure, and so do some other elongated SNRs, e.g., SNR G309.2–00.6 (that \citealt{SokerShiran2025} attributed to the JJEM). The elongated ejecta of SN 1987A, its Keyhole, did not interact yet with the CSM, so its structure must come from the explosion itself and was shaped by jets (e.g., \citealt{Soker2024Keyhole, Soker2024PNSN}).

\section{Summary} 
\label{sec:Summary}

Motivated by the decisive role of point-symmetric CCSNRs in distinguishing between the JJEM and the neutrino-driven explosion mechanism, we examine radio images of SNRs from \cite{Balletal2025}, focusing on the 44 images they classified as known or probable SNRs/strong candidate SNRs. 

In 26 SNRs, radio images do not allow any morphological classification, mainly because the ejecta are already smeared with the ISM; namely, there are no clear boundaries for morphological classification. This large number shows that the ISM has substantially distorted the morphologies of the SNRs that \cite{Balletal2025} studied. This implies that most, or even all, of the SNRs we did classify also suffered some distortion from the ISM. Such an interaction smears and degrades any original point-symmetric morphology (e.g., \citealt{SokerShishkin2025Vela}). 

We find 3 SNRs with robust point-symmetric morphologies. In two SNRs, we identified a robust point-symmetric morphology in the radio images: SNR G308.7+1.4 (Figure \ref{fig:SNRG308714Figure}) and SNR G320.9-0.7 (Figure \ref{fig:SNRG320907Figure}).  We also classify SNR G321.3–3.9 as point-symmetric, following \cite{Soker2024CF}, who identified a point-symmetric structure in SNR G321.3–3.9 based on its eROSITA X-ray image. Just from its radio image, we would have classified SNR G321.3–3.9 as an elongated SNR. This demonstrates the importance of other wave bands in identifying the full morphology of SNRS. 

We find 8 SNRs to have pairs of opposite morphological features that hint at point-symmetric morphologies. However, these features are not sharp and clear enough to declare robust point-symmetric morphologies, and we classify them as  
possible point-symmetric morphology SNRs. We present three examples in Figure \ref{fig:PossibleSNRsFigure}. Our expectation is that the ejecta of all of these SNRs had prominent point-symmetric morphologies before being distorted by the ISM. We further predict that deeper radio observations and observations in other wavebands will solidify point-symmetric morphologies in most, or even all, of these 8 SNRs. 

We classified 7 SNRs as having an elongated morphology. Its most common manifestation is two bright arcs, as we show for three SNRs in Figure \ref{fig:ElongatedSNRsFigure}. We attribute the arcs to the projection of a barrel-shaped structure on the plane of the sky. In principle, the ISM and its magnetic field can shape spherical ejecta to have two opposite arcs (barrel-shaped structure). However, based on similar morphologies of planetary nebulae that are thought to be shaped by jets (e.g., \citealt{BearSoker2017}), other CCSNe that have arcs and show signatures of jets (e.g., SNR G309.2–00.6; \citealt{Soker2023SNRclass}), numerical simulations of shaping by jets (e.g., \citealt{Akashietal2018}), and the discussion above of SNR G321.3–3.9, we attribute the elongated structures to shaping by an energetic pair of jets.   

Overall, we argue that, from the 18 images we could analyze (3 robust point-symmetric SNRs; 8 possible point-symmetric SNRs; 7 elongated morphology SNRs), and counting most possible point-symmetric CCSNRs and most elongated SNRs as real point-symmetric SNRs (as we discussed above), we can estimate the total fraction of point-symmetric SNRs to be much above half of CCSNRs. A better estimate is difficult at this time. This finding is compatible with the prediction of the JJEM, and has no explanation in the framework of the neutrino-driven (delayed-neutrino; neutrino-heating) explosion mechanism. 
Our finding supports the claim that the JJEM is the primary explosion mechanism of CCSNe. 

\section*{Acknowledgments}
We thank Dmitry Shishkin, Amit Kashi, and anonymous referees for useful comments.  
NS thanks the Charles Wolfson Academic Chair at the Technion for the support.

\bibliography{BibReference}{}
\bibliographystyle{aasjournal}

\end{document}